\documentclass[runningheads]{llncs}
\usepackage[T1]{fontenc}
\usepackage{newtxtext}
\usepackage[varvw]{newtxmath}
\usepackage{booktabs,array}
\usepackage[table]{xcolor}
\usepackage{listings}
\definecolor{innerblue}{HTML}{24618A}
\definecolor{outerteal}{HTML}{257568}
\definecolor{codebg}{HTML}{F5F7F9}
\lstdefinestyle{requestjson}{
 basicstyle=\ttfamily\fontsize{7.2}{8.3}\selectfont,
 backgroundcolor=\color{codebg},
 frame=single, framerule=.3pt, framesep=4pt,
 showstringspaces=false, columns=fullflexible,
 keepspaces=true, aboveskip=4pt, belowskip=0pt,
 morestring=[b]", stringstyle=\color{innerblue}
}
\usepackage{graphicx}
\usepackage[hidelinks]{hyperref}
\newcommand{\method}{J\textsuperscript{2}List}

\begin{document}
\title{J\textsuperscript{2}List: Two-Level Listwise Scoring with JEV for Long-Document Reranking}
\titlerunning{J\textsuperscript{2}List: Two-Level Listwise Scoring with JEV for Long-Document Reranking}
\author{Minghan Li\inst{1} \and Eric Gaussier\inst{2}}
\authorrunning{M. Li and E. Gaussier}
\institute{School of Computer Science and Technology, Soochow University, Suzhou, China
\and Univ. Grenoble Alpes, CNRS, Grenoble INP, LIG, 38000 Grenoble, France\\
\email{mhli@suda.edu.cn}, \email{Eric.Gaussier@univ-grenoble-alpes.fr}}
\maketitle
\setcounter{footnote}{0}

\begin{abstract}
Long-document reranking requires identifying relevant evidence and comparing documents, but independently scoring every block incurs substantial inference overhead. We propose \method{}, a training-free, two-level listwise reranker using the JEV decision model. The inner stage jointly scores blocks within each document and selects original evidence by expected relevance (ER); the outer stage uses the same model to compare documents through their evidence, without propagating inner scores. On TREC DL19 and DL23 document ranking, \method{} achieves nDCG@10 of 0.759 and 0.481, respectively. Gains over leading-block and Qwen3-based selection are significant on both datasets. Compared with independent block scoring, inner listwise scoring reduces requests by 97.4\% and input tokens by 57.3\% on DL19, with similar and even higher observed effectiveness. Ablations identify outer listwise comparison as the larger source of effectiveness gains and support ER over most-likely grade (MLG) document scoring.
\end{abstract}

\section{Introduction}

Long-document retrieval supports information access to scientific articles, legal records, and web pages, where relevant evidence may appear in only a few passages~\cite{li2025survey,li2024parade,gao2022mores}.
The opening paragraphs may omit such evidence, while full-document comparison is expensive~\cite{hofstatter2021idcm}.
Reranking therefore involves two linked decisions: \emph{which evidence should represent each document, and how should the represented documents be compared?}

Evidence selection~\cite{keyb,li2023power,evirerank} addresses the first decision while listwise rerankers such as RankGPT and RankZephyr address the second decision by comparing candidates in a common context~\cite{rankgpt,rankzephyr,pradeep2023rankvicuna}. Can one contextual evaluator serve both levels without a separate model invocation for every block?

We propose \method{}, using JEV's graded relevance judgments~\cite{jevdocs} within and across documents. One inner request scores a document's visible blocks; outer requests compare selected evidence across documents. We adopt expected relevance (ER) from prior work~\cite{er}. The new element is the two-level organization of listwise scoring in which inner scores select original passages but are not shown to the outer evaluator, and every candidate participates in outer reranking.

Our contributions are: (1) \textbf{a training-free, two-level listwise framework using JEV and expected relevance (ER)} for block selection and document reranking; (2) \textbf{the highest mean nDCG@10 and MAP on DL19 and DL23} among evaluated and previously reported methods; and (3) \textbf{extensive controlled comparisons and ablations} demonstrating the effectiveness of outer listwise scoring, the advantage of ER for document ranking, and substantial request and token savings from inner listwise scoring.

\section{Related Work}
\textbf{Selecting evidence from long documents.}
CogLTX identifies salient text~\cite{cogltx}; KeyBLD uses local block pre-ranking~\cite{keyb,li2023power}. EviRerank combines block selection, adaptive budgeting, and summary cues, including listwise reranking~\cite{evirerank}. RankLLaMA learns pointwise relevance through fine-tuning~\cite{rankllama}. We instead reuse one evaluator at both granularities without additional selector training.

\textbf{Graded and contextual relevance scoring.}
Zhuang et al.~\cite{er} derive ER from fine-grained relevance-label probabilities. RankGPT and RankZephyr generate orderings through sliding-window comparisons~\cite{rankgpt,rankzephyr}
. ListT5 uses fusion-in-decoder~\cite{yoon2024listt5}; FIRST ranks from first-token logits~\cite{gangireddy2024first}. Pairwise and setwise prompting offer alternative comparisons~\cite{qin2024prp,zhuang2024setwise}. Our \emph{listwise scoring} conditions item scores on a jointly visible list, then sorts by ER. It requires neither permutation generation nor the listwise training used by RankT5~\cite{zhuang2023rankt5}. We apply this interface at both evidence and document levels.

\section{Two-Level Listwise Scoring}
\begin{figure}[t]
\centering
\includegraphics[width=0.95\textwidth]{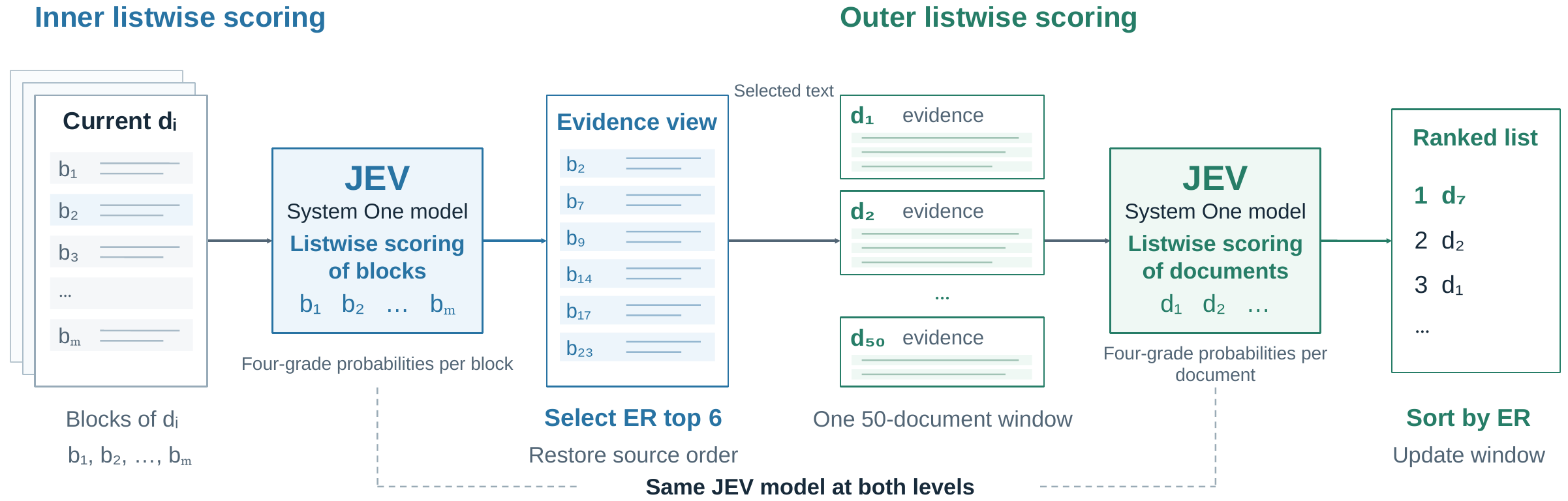}
\caption{Two-level listwise scoring with one JEV model. The inner stage jointly scores a document's blocks, selects ER top-$k$ evidence, and restores source order. The outer stage compares evidence views in overlapping windows and updates their order by ER. Each item receives its own four-grade distribution; only selected original text passes between stages. 
}
\label{fig:framework}
\end{figure}

Given query $q$ and an ordered candidate list $D_q=(d_1,\ldots,d_N)$, \method{} returns a permutation of its $N$ documents (Fig.~\ref{fig:framework}). The evaluator $J$ receives shared context $C$ and one named Score question per item $x$, returning probabilities $p_g(x\mid q,C)$ for grades $g\in\{0,1,2,3\}$.\footnote{Grade 0 corresponds to non relevant documents, while grades $\geq1$ correspond to (at least partly) relevant ones. This explains why the sum in Eq.~\ref{eq:er} starts at $1$.} Following Zhuang et al.~\cite{er}, both stages use
\begin{equation}
 r(x\mid q,C)=\frac{1}{3}\sum_{g=1}^{3}g\,p_g(x\mid q,C).
 \label{eq:er}
\end{equation}
Each item's distribution sums to one; probabilities are not normalized across items. Dividing by the maximum grade, 3, maps ER to $[0,1]$ without changing order. We use probabilities returned by JEV, rather than label-token likelihoods~\cite{er}.

\textbf{Inner listwise block scoring.}
We truncate each body to $L$ tokens and segment it into non-overlapping blocks of at most $\ell$ tokens using a CogLTX-inspired dynamic program~\cite{cogltx}. Boundary costs are 0 for newlines, 1 for sentence punctuation, 2 for commas, and 8 for forced cuts, plus 4 per block. Each inner request jointly exposes the query, optional title, and all blocks. Per-block questions distinguish irrelevant text, topic overlap, partial evidence, and direct evidence. We stably sort by ER, admit at most $k$ blocks within $E$ tokens, and restore source order. With $\ell=63$, $k=6$, and $E=384$, six full blocks occupy at most 378 source tokens.

\textbf{Evidence views and requests.}
Figure~\ref{fig:requests} shows the listwise requests. Each API call submits one shared state and a Score question for every item; every question sees the entire state. Inner state contains all visible blocks of one document; outer state contains all document views in a window. Views retain source block numbers and optional titles (at most 64 tokens), without inner scores, URLs, or summaries.

\begin{figure}[!ht]
\centering
\hspace*{.02\linewidth}%
\begin{minipage}[t]{.44\linewidth}
{\small\bfseries\color{innerblue}Inner listwise request}\par
{\scriptsize All $m$ blocks; $m$ Score questions; one API call.\par}
\begin{lstlisting}[style=requestjson,rulecolor=\color{innerblue}]
{
 "query": q,
 "document": {
  "title": title,
  "blocks": {
   "b0000": block_0,
   "b0001": block_1, ...
  }
 }
}
\end{lstlisting}
\par\smallskip
{\scriptsize\textbf{Instruction template for every block:} Rate block \texttt{<block\_id>} for the query. Compare evidence usefulness across blocks in this document using the same standard. Credit actual answer evidence, not topic overlap.\par}

\end{minipage}\hfill
\begin{minipage}[t]{.44\linewidth}
{\small\bfseries\color{outerteal}Outer listwise request}\par
{\scriptsize All $w$ documents; $w$ Score questions; one API call.\par}
\begin{lstlisting}[style=requestjson,rulecolor=\color{outerteal}]
{
 "query": q,
 "documents": {
  "d000": {
   "title": title, "num_blocks": m,
   "evidence": [
    {"block": 2, "text": text_2},
    {"block": 7, "text": text_7}, ...]
  }, "d001": other_view, ...
 } }
\end{lstlisting}
\par\smallskip
{\scriptsize\textbf{Instruction template for every document:} Rate document \texttt{<doc\_id>} for the query from its own evidence. Compare documents in this window using the same relevance standard. Credit directness and completeness; topic overlap alone is insufficient.\par}

\end{minipage}%
\hspace*{.02\linewidth}\par
\caption{Listwise request structure. All item-specific Score questions are submitted together against the same shared state. Instruction templates reproduce the runtime wording with item keys abstracted: \texttt{<block\_id>} or \texttt{<doc\_id>} is instantiated for every item. Each question uses the four-grade rubric; probabilities yield ER (Eq.~\ref{eq:er}). Titles are optional and ellipses omit items.}
\label{fig:requests}
\end{figure}

\textbf{Outer listwise document reranking.}
The outer rubric distinguishes irrelevant, relevant but incomplete, highly relevant, and perfectly relevant documents. We stably sort each window by ER and replace its positions in the candidate list. Starting at the tail, we move toward the head with width $w$ and stride $s$. For 100 candidates, $w=50$, $s=25$, and one pass give windows $[50,100)$, $[25,75)$, and $[0,50)$ in the successively updated list. Every candidate is evaluated. Scores determine order only within their own window and are not averaged across contexts.

\textbf{Request complexity.}
For $Q$ queries with $N$ candidates each and $M$ blocks in total, inner sharing uses $QN$ rather than $M$ requests. The above outer setting uses $3Q$ requests. We separately measure input tokens.

\section{Experiments}
\subsection{Experimental Setup}
\textbf{Datasets and evaluation.}
We rerank official top-100 document\footnote{Note that we focus on document ranking task rather than passage ranking.} candidates for 43 DL19 and 82 DL23 queries~\cite{trecdl19,trecdl23}. DL19 uses MS MARCO v1 document set; DL23 uses v2.
We report mean nDCG@10 with linear gains and MAP with grades $\geq1$ relevant. AP's denominator includes all relevant qrels, including documents outside the candidates. Significance uses two-sided paired $t$-tests over queries ($p<0.05$, unadjusted).

\textbf{Implementation.}
All our methods receive the same body prefix ($L=4096$ tokens) and available title (at most 64 tokens). Evidence-based methods use $\ell=63$, $k=6$, and $E=384$, except in the evidence-length ablation. Budgets use \texttt{cl100k\_base} from \texttt{tiktoken}\footnote{\url{https://github.com/openai/tiktoken}}; API-reported usage measures JEV input tokens. JEV scoring uses version 1.13.0 and ER unless stated otherwise; listwise document scoring uses one backward $50/25$ window pass. We developed the configuration on DL19 and applied it unchanged to DL23.

\textbf{Baselines and controls.}
Direct JEV and Qwen3-Reranker-0.6B~\cite{zhang2025qwen3} independently score document prefixes without block selection, using ER and native yes/no scores, respectively. To isolate evidence selection, we fix the listwise JEV outer stage and compare leading blocks, BM25 ($k_1=1.2$, $b=0.75$), and pointwise Qwen3 selection under the same six-block limit and evidence cap.
Table~\ref{tab:main} also includes published
EviRerank results~\cite{evirerank} under their original
model and input-budget settings.

On DL19, we cross pointwise and listwise scoring at both levels (Table~\ref{tab:controls}). Pointwise requests expose one item; listwise requests expose multiple items. Block instructions, labels, and evidence budgets are fixed. The pointwise--pointwise pipeline is a KeyB-style JEV adaptation, distinct from trained KeyBLD~\cite{keyb,li2023power}. DL23 additionally compares the two inner scorers with the listwise outer stage fixed.

\begin{table}[!t]
\caption{Document reranking on DL19/DL23 document ranking datasets. 
Underlining marks previous SOTA (EviRerank) values; shading marks \method{}. Superscripts $l$, $b$, and $q$ denote significant gains over leading-block, BM25, and pointwise Qwen3 selection ($p<0.05$).}
\label{tab:main}
\centering
\small
\setlength{\tabcolsep}{3pt}
\begin{tabular}{p{49mm}lrrrr}
\toprule
& & \multicolumn{2}{c}{DL19}
  & \multicolumn{2}{c}{DL23}\\
Method & \shortstack[l]{Document\\scoring}
& nDCG@10 & MAP & nDCG@10 & MAP\\
\midrule

\multicolumn{6}{l}{
\emph{Literature results reported by EviRerank~\cite{evirerank}}}\\
KeyB (BERT block selection)
& Pointwise & 0.697 & 0.283 & 0.364 & 0.128\\
Document input + RankLLaMA
& Pointwise & 0.701 & 0.288 & 0.386 & 0.133\\
EviRerank (BM25 selection)
& Pointwise & \underline{0.744} & 0.302 & 0.457 & 0.154\\
EviRerank (cross-encoder selection)
& Pointwise & 0.743 & \underline{0.307} & \underline{0.475} & \underline{0.157}\\
Document prefix + RankZephyr-7B
& Listwise & 0.677 & 0.277 & 0.427 & 0.138\\
EviRerank + RankZephyr-7B
& Listwise & 0.726 & 0.291 & 0.473 & 0.152\\

\midrule
\multicolumn{6}{l}{
\emph{Our experiments on identical official top-100 candidates}}\\
Initial candidate order
& --- & 0.516 & 0.237 & 0.295 & 0.105\\
Document input + JEV
& Pointwise & 0.724 & 0.310 & 0.425 & 0.148\\
Document input + Qwen3-Reranker
& Pointwise & 0.661 & 0.284 & 0.415 & 0.141\\

\midrule
Leading-block selection + JEV
& Listwise & 0.690 & 0.286 & 0.413 & 0.146\\
BM25 block selection + JEV
& Listwise & 0.715 & 0.305 & 0.469 & 0.160\\
Pointwise Qwen3 selection + JEV
& Listwise & 0.732 & 0.309 & 0.462 & 0.162\\
\rowcolor{black!8}
\method{} (listwise JEV block selection)
& Listwise
& $\mathbf{0.759}^{lbq}$
& $\mathbf{0.312}^{l}$
& $\mathbf{0.481}^{lq}$
& $\mathbf{0.164}^{l}$\\
\bottomrule
\end{tabular}
\end{table}

\subsection{Reranking Effectiveness}
\method{} achieves the highest mean nDCG@10 and MAP among the methods in Table~\ref{tab:main} on both datasets. Relative to direct JEV scoring, nDCG@10 improves by 4.7\% on DL19 and 13.1\% on DL23; both metrics improve significantly on DL23. Relative to direct Qwen3, the nDCG@10 gains are 14.9\% and 15.8\%, with significant gains in both metrics on both datasets.

With the outer stage fixed, nDCG@10 gains over leading-block and pointwise Qwen3 selection are significant on both datasets, and over BM25 on DL19. MAP gains over leading blocks are also significant on both datasets. Thus, selecting query-relevant evidence improves on retaining the document beginning, while the advantage over stronger selectors varies by dataset.

\subsection{Effectiveness and Efficiency of Two-Level Scoring}

Table~\ref{tab:controls}(a) separates the contributions of the
inner and outer scoring stages.
With listwise inner evidence fixed, outer listwise scoring
improves nDCG@10 from 0.708 to 0.759,
a significant improvement.
Changing only inner scoring yields small
effectiveness differences.

\begin{table}[!ht]
\caption{(a) DL19 two-level controls with the same evidence budget. (b) Scoring-rule ablations: nDCG@10 on both datasets, reusing inner predictions. * mark significant differences from ER--ER ($p<0.05$); shading marks \method{} default.
}
\label{tab:controls}\label{tab:score_ablation}
\centering\small
\begin{minipage}[t]{.50\linewidth}
\centering
\textbf{(a) Scoring context on DL19}\par\smallskip
\setlength{\tabcolsep}{3pt}
\begin{tabular}{llrr}
\toprule
Block & Document & nDCG@10 & MAP\\
\midrule
Pointwise & Pointwise & 0.699 & 0.306\\
Listwise & Pointwise & 0.708 & 0.307\\
Pointwise & Listwise & 0.753 & 0.312\\
\rowcolor{black!8}
Listwise & Listwise & \textbf{0.759} & \textbf{0.312}\\
\bottomrule
\end{tabular}
\end{minipage}\hfill
\begin{minipage}[t]{.45\linewidth}
\centering
\textbf{(b) Scoring rules}\par\smallskip
\setlength{\tabcolsep}{5pt}
\begin{tabular}{llrr}
\toprule
Inner & Outer & DL19 & DL23\\
\midrule
\rowcolor{black!8}
ER & ER & \textbf{0.759} & \textbf{0.481}\\
MLG & ER & 0.752 & 0.473\\
ER & MLG & $0.732^{*}$ & $0.451^{*}$\\
MLG & MLG & $0.729^{*}$ & $0.447^{*}$\\
\bottomrule
\end{tabular}
\end{minipage}
\end{table}

\begin{figure}[t]
\centering
\includegraphics[width=.9\textwidth]
{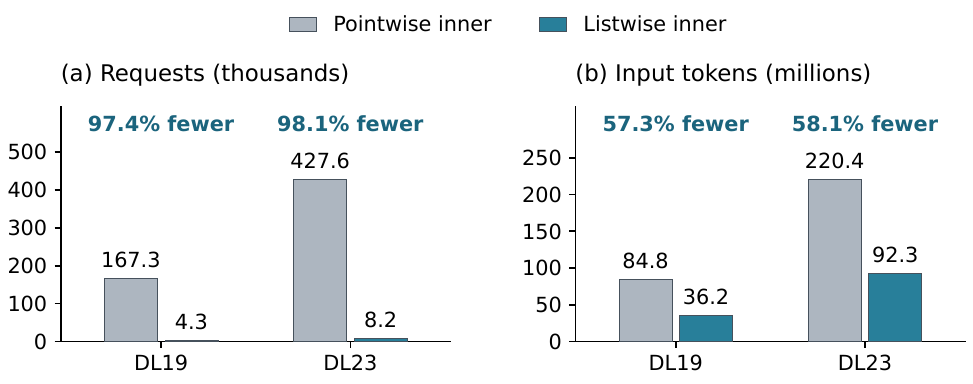}
\caption{Inner-stage requests and API input tokens on DL19 (43 queries) and DL23 (82 queries), aggregated over completed tasks. Both scorers share the evidence budget and listwise outer stage. Percentages are reductions from pointwise scoring; outer resources are excluded.}
\label{fig:inner-efficiency}
\end{figure}

Inner listwise scoring substantially reduces resource use
(Fig.~\ref{fig:inner-efficiency}).
It requires over 97\% fewer requests and approximately 58\%
fewer input tokens than independent block scoring on both
datasets, with similar observed effectiveness.
Including the common outer stage, input-token savings remain
approximately 55--56\%.
Outer listwise scoring primarily reduces requests:
on DL19 it uses 129 rather than 4,300 requests, with similar
input-token consumption (4.04 versus 3.84 million).

\subsection{Evidence Selection and Scoring Ablations}
We report additional ablation studies during our experiments.

\textbf{Evidence selection.} On DL19, selecting six rather than three blocks raises nDCG@10 from 0.741 to 0.759 and MAP from 0.309 to 0.312, while increasing mean body evidence from 164.4 to 324.8 tokens. This comparison varies evidence amount under a common cap. We tried an extra JEV Choice request that selects among the $\binom{6}{3}=20$ three-block subsets of the ER top six. 
However, it only obtains
0.739 nDCG@10 and 0.311 MAP, providing no nDCG@10 gain over direct top-three or top-six selection.

\textbf{Scoring rule.} 
We replace ER with the most-likely grade (MLG): $\arg\max_g p_g$, while retaining stable sorting. Using MLG for outer scoring significantly lowers nDCG@10 on DL19 (0.759 to 0.732) and DL23 (0.481 to 0.451); replacing only inner ER yields no significant difference (Table~\ref{tab:score_ablation}(b)). Retaining the relevance distribution is therefore particularly useful for outer document ranking.

\section{Conclusion}

We introduce \method{}, a training-free framework applying the \textbf{JEV decision model to long-document reranking through novel two-level listwise scoring}. The same evaluator uses \textbf{expected relevance (ER) from graded relevance distributions} for evidence selection and document comparison. 
On DL19 and DL23, \method{} achieves the highest
mean nDCG@10 and MAP among the evaluated and
previously reported methods.
Ablations show that \textbf{outer listwise scoring drives the largest effectiveness gains}, document-level ER outperforms hard-grade scoring, and inner listwise scoring substantially reduces requests and input tokens with similar effectiveness. 

\label{maintextend}
\clearpage
\label{referencesstart}
\bibliographystyle{splncs04}
\bibliography{references}

\begin{thebibliography}{10}
\providecommand{\url}[1]{\texttt{#1}}
\providecommand{\urlprefix}{URL }
\providecommand{\doi}[1]{https://doi.org/#1}

\bibitem{trecdl19}
Craswell, N., Mitra, B., Yilmaz, E., Campos, D., Voorhees, E.M.: Overview of
  the trec 2019 deep learning track (2020),
  \url{https://arxiv.org/abs/2003.07820}

\bibitem{trecdl23}
Craswell, N., Mitra, B., Yilmaz, E., Rahmani, H.A., Campos, D., Lin, J.,
  Voorhees, E.M., Soboroff, I.: Overview of the trec 2023 deep learning track
  (2025), \url{https://arxiv.org/abs/2507.08890}

\bibitem{cogltx}
Ding, M., Zhou, C., Yang, H., Tang, J.: Cogltx: Applying bert to long texts.
  Advances in Neural Information Processing Systems  \textbf{33},  12792--12804
  (2020)

\bibitem{gangireddy2024first}
{Gangi Reddy}, R., Doo, J., Xu, Y., Sultan, M.A., Swain, D., Sil, A., Ji, H.:
  {FIRST}: Faster improved listwise reranking with single token decoding. In:
  Proceedings of the 2024 Conference on Empirical Methods in Natural Language
  Processing. pp. 8642--8652. Association for Computational Linguistics (2024).
  \doi{10.18653/v1/2024.emnlp-main.491}

\bibitem{gao2022mores}
Gao, L., Callan, J.: Long document re-ranking with modular re-ranker. In:
  Proceedings of the 45th International ACM SIGIR Conference on Research and
  Development in Information Retrieval. pp. 2371--2376. ACM (2022).
  \doi{10.1145/3477495.3531860}

\bibitem{hofstatter2021idcm}
Hofst{\"a}tter, S., Mitra, B., Zamani, H., Craswell, N., Hanbury, A.:
  Intra-document cascading: Learning to select passages for neural document
  ranking. In: Proceedings of the 44th International ACM SIGIR Conference on
  Research and Development in Information Retrieval. pp. 1349--1358 (2021)

\bibitem{li2024parade}
Li, C., Yates, A., MacAvaney, S., He, B., Sun, Y.: {PARADE}: Passage
  representation aggregation for document reranking. ACM Transactions on
  Information Systems  \textbf{42}(2),  36:1--36:26 (2024).
  \doi{10.1145/3600088}

\bibitem{keyb}
Li, M., Gaussier, E.: Keybld: Selecting key blocks with local pre-ranking for
  long document information retrieval. In: Proceedings of the 44th
  International ACM SIGIR Conference on Research and Development in Information
  Retrieval. pp. 2207--2211 (2021)

\bibitem{evirerank}
Li, M., Gaussier, E., Li, J., Zhou, G.: Evirerank: Adaptive evidence
  construction for long-document llm reranking. arXiv preprint arXiv:2411.06254
   (2026), \url{https://arxiv.org/abs/2411.06254}

\bibitem{li2023power}
Li, M., Popa, D.N., Chagnon, J., Cinar, Y.G., Gaussier, E.: The power of
  selecting key blocks with local pre-ranking for long document information
  retrieval. ACM Transactions on Information Systems  \textbf{41}(3),  1--35
  (2023)

\bibitem{li2025survey}
Li, M., Zhang, Y., Lv, T., Zhao, S., Luo, M., Nie, E., Zhou, G.: A survey of
  long-document retrieval in the plm and llm era. ACM Transactions on
  Information Systems  (Sep 2026). \doi{10.1145/3849382}

\bibitem{rankllama}
Ma, X., Wang, L., Yang, N., Wei, F., Lin, J.: Fine-tuning llama for multi-stage
  text retrieval. In: Proceedings of the 47th International ACM SIGIR
  Conference on Research and Development in Information Retrieval. pp.
  2421--2425 (2024)

\bibitem{pradeep2023rankvicuna}
Pradeep, R., Sharifymoghaddam, S., Lin, J.: {RankVicuna}: Zero-shot listwise
  document reranking with open-source large language models. arXiv preprint
  arXiv:2309.15088  (2023), \url{https://arxiv.org/abs/2309.15088}

\bibitem{rankzephyr}
Pradeep, R., Sharifymoghaddam, S., Lin, J.: Rankzephyr: Effective and robust
  zero-shot listwise reranking is a breeze! arXiv preprint arXiv:2312.02724
  (2023), \url{https://arxiv.org/abs/2312.02724}

\bibitem{qin2024prp}
Qin, Z., Jagerman, R., Hui, K., Zhuang, H., Wu, J., Yan, L., Shen, J., Liu, T.,
  Liu, J., Metzler, D., Wang, X., Bendersky, M.: Large language models are
  effective text rankers with pairwise ranking prompting. In: Findings of the
  Association for Computational Linguistics: NAACL 2024. pp. 1504--1518.
  Association for Computational Linguistics (2024).
  \doi{10.18653/v1/2024.findings-naacl.97}

\bibitem{rankgpt}
Sun, W., Yan, L., Ma, X., Wang, S., Ren, P., Chen, Z., Yin, D., Ren, Z.: Is
  {C}hat{GPT} good at search? investigating large language models as re-ranking
  agents. In: Proceedings of the 2023 Conference on Empirical Methods in
  Natural Language Processing. pp. 14918--14937. Association for Computational
  Linguistics, Singapore (Dec 2023). \doi{10.18653/v1/2023.emnlp-main.923}

\bibitem{jevdocs}
{TypeSafe AI}: Jev: Score api documentation (2026),
  \url{https://docs.typesafe.ai/primitives/score}, accessed: 2026-10-05

\bibitem{yoon2024listt5}
Yoon, S., Choi, E., Kim, J., Yun, H., Kim, Y., Hwang, S.w.: Listt5: Listwise
  reranking with fusion-in-decoder improves zero-shot retrieval. In:
  Proceedings of the 62nd Annual Meeting of the Association for Computational
  Linguistics (Volume 1: Long Papers). pp. 2287--2308 (2024)

\bibitem{zhang2025qwen3}
Zhang, Y., Li, M., Long, D., Zhang, X., Lin, H., Yang, B., Xie, P., Yang, A.,
  Liu, D., Lin, J., Huang, F., Zhou, J.: {Qwen3 Embedding}: Advancing text
  embedding and reranking through foundation models. arXiv preprint
  arXiv:2506.05176  (2025), \url{https://arxiv.org/abs/2506.05176}

\bibitem{er}
Zhuang, H., Qin, Z., Hui, K., Wu, J., Yan, L., Wang, X., Bendersky, M.: Beyond
  yes and no: Improving zero-shot {LLM} rankers via scoring fine-grained
  relevance labels. In: Proceedings of the 2024 Conference of the {N}orth
  {A}merican Chapter of the {A}ssociation for {C}omputational {L}inguistics:
  Human Language Technologies (Volume 2: Short Papers). pp. 358--370.
  Association for Computational Linguistics, Mexico City, Mexico (Jun 2024).
  \doi{10.18653/v1/2024.naacl-short.31}

\bibitem{zhuang2023rankt5}
Zhuang, H., Qin, Z., Jagerman, R., Hui, K., Ma, J., Lu, J., Ni, J., Wang, X.,
  Bendersky, M.: {RankT5}: Fine-tuning {T5} for text ranking with ranking
  losses. In: Proceedings of the 46th International ACM SIGIR Conference on
  Research and Development in Information Retrieval. pp. 2308--2313. ACM
  (2023). \doi{10.1145/3539618.3592047}

\bibitem{zhuang2024setwise}
Zhuang, S., Zhuang, H., Koopman, B., Zuccon, G.: A setwise approach for
  effective and highly efficient zero-shot ranking with large language models.
  In: Proceedings of the 47th International ACM SIGIR Conference on Research
  and Development in Information Retrieval. pp. 38--47. ACM (2024).
  \doi{10.1145/3626772.3657813}

\end{thebibliography}
\end{document}